\documentclass[
aps,
reprint,
preprintnumbers,
nofootinbib,
superscriptaddress
]{revtex4-2}

\usepackage[T1]{fontenc}
\usepackage[utf8]{inputenc}
\usepackage{lmodern}

\usepackage{amsmath,amssymb,amsfonts}
\usepackage{graphicx}
\usepackage{xcolor}
\usepackage{orcidlink}
\usepackage{hyperref}
\usepackage{comment}
\usepackage[normalem]{ulem} 

\usepackage{tikz}
\usepackage{quantikz}
\usetikzlibrary{calc,decorations.pathreplacing,arrows.meta, positioning, shapes.geometric}

\definecolor{linkblue}{HTML}{0A4F8A}

\hypersetup{
  colorlinks=true,
  linkcolor=linkblue,
  citecolor=linkblue,
  urlcolor=linkblue
}

\usepackage{ragged2e}
\usepackage{caption}

\DeclareCaptionJustification{myjustifying}{\justifying}

\usepackage[labelfont=bf,labelsep=colon]{caption}
\begin{document}
\preprint{CERN-TH-2026-362}

\title{False vacuum decay near a tricritical point on quantum hardware}

\author{Joana Fraxanet}
\email{joana.fraxanet@ibm.com}
\affiliation{IBM Research}

\author{James Ingoldby,\orcidlink{0000-0002-4690-3163}}
\email{james.allan.ingoldby@cern.ch}
\affiliation{CERN, Theoretical Physics Department, CH-1211 Geneva, Switzerland\\[0.35em]}

\author{Michael Spannowsky\,\orcidlink{0000-0002-8362-0576}}
\email{michael.spannowsky@kit.edu}
\affiliation{Institute for Theoretical Physics,\\ Karlsruhe Institute of Technology, Karlsruhe 76128, Germany\\[0.35em]}
\affiliation{{Institute for Quantum Materials and Technologies, Karlsruhe Institute of Technology, Karlsruhe 76131, Germany}\\[0.35em]}

\author{Simon Williams\,\orcidlink{0000-0001-8540-0780}}
\email[Corresponding author: ]{simon.williams@kit.edu}
\affiliation{Institute for Theoretical Physics,\\ Karlsruhe Institute of Technology, Karlsruhe 76128, Germany\\[0.35em]}
\affiliation{{Institute for Quantum Materials and Technologies, Karlsruhe Institute of Technology, Karlsruhe 76131, Germany}\\[0.35em]}

\author{Matthew Wingate\,\orcidlink{0000-0001-6568-988X}}
\email{m.wingate@damtp.cam.ac.uk}
\affiliation{DAMTP, University of Cambridge, Cambridge CB3 0WA, UK}

\begin{abstract}
False-vacuum decay is a paradigmatic non-perturbative phenomenon whose real-time dynamics remain challenging to simulate classically. Quantum computers offer a promising alternative, but resolving these dynamics on noisy hardware requires careful validation. The O’Brien--Fendley spin chain provides a controlled setting to test semiclassical predictions and assess the capabilities of present-day quantum processors. The model supports a phase with three coexisting vacua, near to its tricritical point, whose degeneracy is lifted by a longitudinal symmetry-breaking magnetic field to produce metastable states. We show using tensor-network simulations that the decay rates exhibit the expected semiclassical scaling, consistent with predictions based on an independently calculated kink mass. We implement the corresponding Trotterised dynamics on an IBM quantum processor using 80 qubits. Benchmarking the hardware results against TDVP and noiseless Trotterised tensor-network simulations distinguishes Trotterisation errors from hardware noise and identifies the limitations imposed by circuit depth. Among the error-mitigation techniques tested, operator decoherence renormalisation substantially improves agreement with noiseless circuit simulations, enabling the hardware measurements to resolve how false-vacuum dynamics depends on the magnetic field strength.
\end{abstract}

\maketitle


\section{Introduction}
\label{sec:introduction}

\begin{figure*}
    \centering
    \includegraphics[width=\textwidth]{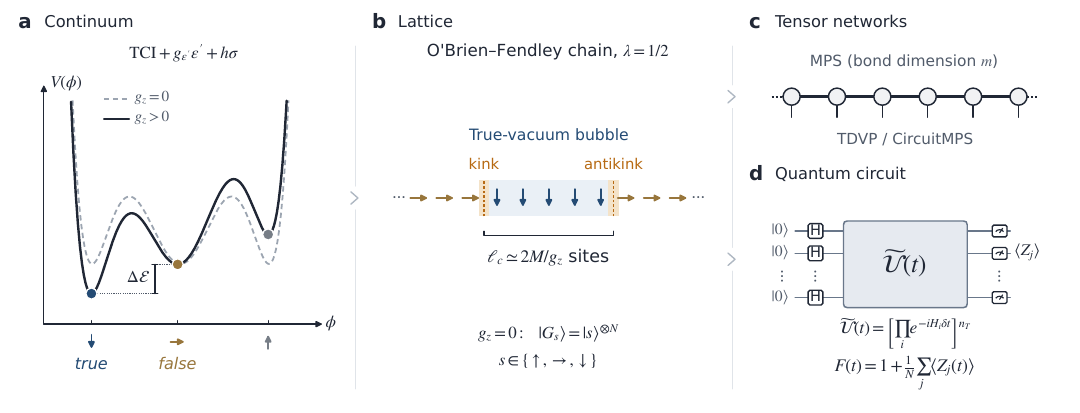}
    \caption{ Schematic overview of false-vacuum decay in the O'Brien--Fendley model and its simulation using tensor networks and quantum circuits. (a) Sketch of the Landau--Ginzburg potential versus magnetisation in the $z$-direction in the deformed tricritical Ising theory, showing how a longitudinal magnetic field (solid) lifts the degeneracy of the three vacua (dashed). (b) Lattice realisation at $\lambda=1/2$, illustrating the nucleation of a bubble of true vacuum bounded by a kink--antikink pair. (c) Matrix product state representation used to simulate the full Hamiltonian and Trotterised dynamics using TDVP and \texttt{CircuitMPS}, respectively. (d) Quantum circuit for preparing the initial false vacuum, implementing Trotterised time evolution and measuring local magnetisation, from which $F_Z(t)$ is constructed.}
    \label{fig:schematic}
\end{figure*}

False-vacuum decay is a fundamentally non-perturbative phenomenon in quantum field theory, in which a metastable vacuum decays through the nucleation and expansion of true-vacuum bubbles~\cite {Coleman:1977py, Callan:1977pt}. This process is relevant to a wide range of physical phenomena, from cosmological phase transitions to condensed-matter and quantum many-body systems~\cite{Athron:2023xlk,Devoto:2022qen,Zenesini:2023afv}. Despite its fundamental importance, false-vacuum decay remains challenging to study from first principles because generic classical simulations of real-time quantum dynamics scale exponentially. Conventional Euclidean lattice methods cannot directly access real-time evolution due to the so-called ``sign-problem'', whilst Hamiltonian approaches, such as tensor-network methods, are ultimately limited by the growth of entanglement during time evolution~\cite{Preskill:2018fag,Bauer:2022hpo}. These challenges motivate the development of alternative computational approaches that can resolve the non-perturbative dynamics of metastable quantum systems. 

Quantum computers offer a promising alternative for studying the real-time dynamics of non-perturbative systems~\cite{Jordan_2012, Bauer:2023qgm, Afik:2025ejh}, natively representing the many-body wavefunction and simulating the evolution of local Hamiltonians with polynomial computational overheads~\cite{Bauer:2022hpo, DiMeglio:2023nsa}. Already, considerable progress has been made towards quantum simulation of quantum field theories, with algorithms developed to investigate phenomena including confinement and string breaking~\cite{Martinez_2016, PhysRevLett.109.175302, Mildenberger:2022jqr, de2024, Gonzalez-Cuadra:2024xul, Cobos:2025krn}, scattering~\cite{Su:2024uuc, farrell2025, Jha_2025, Abel:2025zxb, Zemlevskiy_2025, Ingoldby:2025bdb, Papaefstathiou_2025, Abel:2026gao, Araz:2026spn, Abel:2026ysl}, and false-vacuum decay~\cite{Milsted:2020jmf, Lagnese:2021grb, Abel_2021, zhu2024, luo2025, Abel:2025pxa, Chao_2026, Pavesic:2026, pavesic2026}. Nevertheless, current quantum devices remain limited by gate errors, finite coherence times and measurement noise, motivating the development of hardware-efficient algorithms that remain capable of probing non-trivial quantum phenomena. Quantum spin chains are particularly attractive in this respect, combining non-trivial many-body dynamics with local interactions and a direct mapping onto qubit degrees of freedom. In this work, we investigate false-vacuum decay in the O'Brien--Fendley spin chain~\cite{OBrien:2017wmx}, which exhibits a tricritical Ising point and a phase with three coexisting vacua. By introducing a symmetry-breaking field that lifts the degeneracy between these vacua, we can prepare a metastable state and study its subsequent real-time evolution.

We develop complementary real-time evolution algorithms using tensor-network and quantum-computing approaches to investigate false-vacuum decay in the O'Brien--Fendley model. Using time-dependent variational principle (TDVP)~\cite{Haegeman:2011zz,Haegeman:2015ezw} and time-evolving block decimation (TEBD)~\cite{PhysRevLett.91.147902, PhysRevLett.93.040502} methods, we simulate the real-time evolution of an initially metastable vacuum and extract its decay rate as a function of the longitudinal field strength. We find that the decay rates exhibit the expected semiclassical scaling. By independently determining the kink mass and effective speed of light, we compare the extracted decay rates with the continuum semiclassical prediction and find that agreement improves as we approach the tricritical point. We then construct quantum circuits and implement the dynamics on an IBM quantum processor using 80 qubits. By comparing the hardware results with both TDVP and TEBD tensor-network simulations, we distinguish the effects of classical truncation errors from those of hardware noise. We investigate the effectiveness of different error-mitigation techniques, demonstrating that operator decoherence renormalisation substantially improves agreement with the noiseless circuit simulations. The resulting hardware measurements resolve the dependence of false-vacuum dynamics on field strength, while highlighting the limitations imposed by circuit depth and device noise.

This paper follows the schematic overview in Fig.~\ref{fig:schematic}. In Secs.~\ref{sec:obf_model} and \ref{sec:fvd}, we introduce the O'Brien--Fendley spin chain and its connection to the continuum description of false-vacuum decay, illustrated in panels (a) and (b). In Sec.~\ref{sec:TNs}, we employ tensor-network methods, illustrated in panel (c), to extract the false-vacuum decay rates and benchmark the Trotterised dynamics. In Sec.~\ref{sec:hardware}, we implement the quantum circuits illustrated in panel (d) on quantum hardware and investigate the effectiveness of different error-mitigation techniques. Finally, we present our conclusions in Sec.~\ref{sec:conclusions}.


\section{The O'Brien--Fendley spin chain}
\label{sec:obf_model}

We study a lattice spin model introduced and analysed by O'Brien and Fendley in Ref.~\cite{OBrien:2017wmx}, which we call the O'Brien--Fendley spin chain. The model has $N$ spin-$1/2$ lattice sites, and we work with a periodic chain so that the $N$th site neighbours the first. We use $X_j$, $Y_j$, and $Z_j$ to denote Pauli operators, with the site labels $j$ understood modulo $N$. The Hamiltonian can be decomposed into two parts, $H_0=H_I+H_\lambda$, where
\begin{equation}
    H_I = -\sum_{j=1}^N \left(X_j + Z_j Z_{j+1}\right)\,,
    \label{eq:hising}
\end{equation}
is the transverse-field Ising Hamiltonian with equal coefficients for the one- and two-site terms, so that the Hamiltonian is self-dual under Kramers--Wannier duality. 
$H_I$ is also invariant under a global $\mathbb{Z}_2$ spin-flip symmetry generated by $\prod_{j=1}^N X_j$, which acts as $Z_j\to -Z_j$ on every site. The normalisation of $H_I$ fixes the overall energy scale. 

$H_\lambda$ represents a three-site interaction
\begin{equation}
   H_\lambda = \lambda\sum_{j=1}^N\left(
X_jZ_{j+1}Z_{j+2}
+
Z_jZ_{j+1}X_{j+2}
\right)\,,
\label{eq:hlam}
\end{equation}
that preserves both the spin-flip symmetry and the same Kramers--Wannier self-duality~\cite{Seiberg:2024gek} as Eq.~(\ref{eq:hising}), with $\lambda$ a free parameter.

For $0\leq\lambda<\lambda_c$, the model shows critical behaviour, with its long-distance physics governed by the Ising conformal field theory (CFT). At $\lambda=0$, the Hamiltonian reduces to the transverse-field Ising model, while increasing $\lambda$ changes the microscopic theory without altering its infrared universality class. At $\lambda=\lambda_c\approx0.428$ \cite{OBrien:2017wmx}, the infrared theory is instead the tricritical Ising CFT, marking the transition into a gapped phase for $\lambda>\lambda_c$. In the thermodynamic limit $N\to\infty$, this phase has three degenerate vacuum sectors.

This three-vacuum structure is tied to the noninvertible lattice symmetry implementing Kramers--Wannier self-duality. As shown in Ref.~\cite{Seiberg:2024gek}, this symmetry rules out a unique gapped ground state in the limit $N\to\infty$: the theory must either remain gapless or have a ground-state degeneracy that is a multiple of three. In the O'Brien--Fendley model, the gapped phase realises this constraint with three vacua. For generic couplings in this regime, the corresponding three lowest-energy states are split at finite $N$, with splittings that vanish exponentially as $N\to\infty$.

Approaching the transition from the gapped side, $\lambda\to\lambda_c^+$, defines a continuum scaling limit of the lattice model. In this limit the excitation gap vanishes, while energy ratios measured relative to the gap approach finite values characteristic of a continuum quantum field theory. Near the tricritical point, the leading relevant continuum operator generated by varying $\lambda$ away from $\lambda_c$ is the $\epsilon^\prime$ primary of the tricritical Ising CFT \cite{Zou:2017zce,Zou:2019iwr}. We therefore identify the continuum theory obtained by approaching the critical point from the gapped side, $\lambda\to\lambda_c^+$, with the massive branch of the $\epsilon^\prime$-deformed tricritical Ising CFT. This continuum theory is integrable and has three degenerate vacua, with massive kink excitations interpolating between them \cite{Zamolodchikov:1991et}. The truncated conformal space approach has also been applied to simulate false-vacuum decay processes using different deformations of this CFT~\cite{Lencses:2022sfa}.

For our numerical calculations, we work at the special point $\lambda=1/2$ in the gapped phase. This is a frustration-free point identified in Ref.~\cite{OBrien:2017wmx}, where the three ground states are known analytically, remain exactly degenerate even at finite $N$, and are given by
\begin{align}
    \ket{\mathcal{G}_\uparrow} = \ket{\uparrow}^{\otimes N}, 
    \quad \ket{\mathcal{G}_\rightarrow} = \ket{\rightarrow}^{\otimes N}, \quad \ket{\mathcal{G}_\downarrow} = \ket{\downarrow}^{\otimes N}.
    \label{eq:gs}
\end{align}
Here $\ket{\uparrow}$ and $\ket{\downarrow}$ are eigenstates of the Pauli $Z$ operator with eigenvalues $+1$ and $-1$, respectively, while $\ket{\rightarrow}$ is the $+1$ eigenstate of Pauli $X$. For finite $N$, these states are not mutually orthogonal since $\braket{\mathcal{G}_\rightarrow}{\mathcal{G}_\uparrow} = 2^{-N/2}$. Nevertheless, they span the degenerate three-dimensional ground state subspace. 

The point $\lambda=1/2$ is particularly convenient for our quantum simulations for two reasons. First, we can prepare the three degenerate ground states with extremely shallow circuits. We identify the computational basis states $\ket{0}$ and $\ket{1}$ with $\ket{\uparrow}$ and $\ket{\downarrow}$, so that $\ket{\mathcal{G}_\uparrow}$ and $\ket{\mathcal{G}_\downarrow}$ require no nontrivial state preparation, while $\ket{\mathcal{G}_\rightarrow}$ can be obtained by applying a single layer of Hadamard gates to all qubits. Second, $\lambda=1/2$ lies in the gapped phase but remains relatively close to the tricritical point at $\lambda_c\approx0.428$. We therefore expect the low-energy physics to already provide a useful approximation to the massive continuum theory obtained from the $\epsilon^\prime$ deformation discussed above.

We finally introduce a deformation to drive nontrivial real-time dynamics: a longitudinal magnetic field controlled by a coupling $g_z$. The full Hamiltonian that we use is
\begin{equation}
    H = H_I + H_{\lambda=1/2}+g_z\sum_{j=1}^N Z_j\,.
    \label{eq:ham}
\end{equation}
This deformation preserves translation invariance but breaks both the global spin-flip symmetry and the noninvertible Kramers--Wannier symmetry. It also lifts the degeneracy between the three ground states of the undeformed, $\mathbb{Z}_2$-symmetric theory. For small positive $g_z$, the energy of $\ket{\mathcal{G}_\uparrow}$ is raised relative to $\ket{\mathcal{G}_\rightarrow}$, while that of $\ket{\mathcal{G}_\downarrow}$ is lowered. This splitting sets the stage for the real-time transitions between these low-energy states that we study in Sec.~\ref{sec:fvd}.

Related studies have explored this class of lattice spin models for different purposes. Ref.~\cite{Milsted:2020jmf} used tensor-network methods to study scattering processes elsewhere in the phase diagram, while Ref.~\cite{Samanta:2025ynu} developed quantum algorithms to prepare the model's ground state.


\section{False Vacuum Decay}
\label{sec:fvd}

Within quantum spin chains and quantum field theories, false vacuum decay can occur when a system admits distinct, spatially homogeneous vacuum states. When the degeneracy between these vacua is lifted, the higher-energy state may remain long-lived as a metastable state known as the \emph{false vacuum}, while the lowest-energy state is called the \emph{true vacuum}. The metastability arises because creating a finite region of true vacuum within the false vacuum incurs an energy cost associated with the interfaces between the two vacua. For sufficiently small regions, this cost outweighs the reduction in bulk energy, suppressing the decay of the initially homogeneous state. Nevertheless, quantum tunnelling can nucleate sufficiently large bubbles of true vacuum, which then expand into the surrounding false vacuum.

The subsequent evolution of these bubbles, including the propagation and collisions of their boundaries and the eventual redistribution of energy among excitations, constitutes a non-equilibrium, real-time dynamics problem. Understanding these processes, and the system's eventual thermalisation, motivates the quantum simulation methods developed in this work. However, the nucleation rate itself can be calculated semiclassically in the continuum limit using the Euclidean path-integral formalism.

Kobzarev, Okun, and Voloshin pioneered the theory of false vacuum decay~\cite {Kobzarev:1974cp}, and Coleman and Callan later developed it in the Euclidean path-integral framework~\cite {Coleman:1977py,Callan:1977pt}. In 1+1 dimensions, the nucleation rate per unit length, $\gamma$, takes a particularly simple form in the thin-wall limit, in which the size of a nucleated bubble is large compared with the thickness of its walls. Including the semiclassical prefactor, the result obtained by Voloshin~\cite{Voloshin:1985id} is
\begin{equation}
\gamma = \frac{\Delta\mathcal{E}}{2\pi}
\exp\left(-\frac{\pi M^2}{\Delta\mathcal{E}}\right),
\label{eq:nucl-rate-continuum}
\end{equation}
where $M$ is the mass of a kink interpolating between the two vacua in the degenerate limit, and $\Delta\mathcal{E}$ is the difference between their energy densities.

The nucleation rate per unit length can also be used to estimate the rate at which the false vacuum decays at a given point in space. In the thin-wall approximation, the energy of a bubble of length $\ell$, relative to the false vacuum, is $E(\ell)\approx 2M-\ell\Delta\mathcal{E}$, where the first term is the energy of the kink–antikink pair and the second is the reduction in bulk energy. Energy conservation therefore fixes the bubble length at nucleation to $\ell_c=2M/\Delta\mathcal{E}$, known as the critical bubble length. Since a nucleated bubble initially occupies a region of this length~\cite{Lagnese:2021grb}, the decay rate at a given spatial point is approximately
\begin{equation}
    \Gamma \approx \gamma \ell_c = \frac{M}{\pi}\exp\left(-\frac{\pi M^2}{\Delta\mathcal{E}}\right),
    \label{eq:dec-rate-continuum}
\end{equation}
where the subsequent expansion of nucleated bubbles is neglected. 

Eq.~(\ref{eq:nucl-rate-continuum}) relies on a semiclassical approximation, which is valid provided the exponent factor $\pi M^2/\Delta\mathcal{E}$ is large compared with unity. Assuming that the bubble wall has characteristic width of order the inverse kink mass $1/M$, this condition for validity is parametrically equivalent to the thin-wall condition $\ell_c\gg 1/M$. Although derived in continuum quantum field theory, Eqs.~(\ref{eq:nucl-rate-continuum}) and (\ref{eq:dec-rate-continuum}) are expected to remain approximately valid for quantum spin chains sufficiently close to a relativistic continuum limit.

To connect these predictions with observables accessible in real-time lattice simulations, we generalise a quantity introduced in Ref.~\cite{Lagnese:2021grb}. Consider a local observable $\mathcal O$ whose expectation values distinguish the false and true vacua, denoted by $\langle\mathcal O\rangle_F$ and $\langle\mathcal O\rangle_T$, respectively. We define the normalised quantity
\begin{equation}
    F_{\cal O}(t) = \frac{\langle \mathcal O(t)\rangle - \langle \mathcal O \rangle_T}{\langle \mathcal O\rangle_F - \langle \mathcal O \rangle_T}\,,
    \label{eq:fdef}
\end{equation}
which takes the value \(1\) in the false vacuum and \(0\) in the true vacuum. When the system consists predominantly of regions resembling these two vacua, \(F_{\mathcal O}(t)\) provides an estimate of the fraction of the system remaining in the false vacuum. Neglecting the subsequent growth of nucleated bubbles, this fraction is expected to decay approximately exponentially, \(F_{\mathcal O}(t)\sim e^{-\Gamma t}\), allowing the decay rate extracted from real-time simulations to be compared with Eq.~(\ref{eq:dec-rate-continuum}).


\section{Tensor-network simulation of false-vacuum decay}\label{sec:TNs}

To investigate false-vacuum decay in the O'Brien--Fendley model, we employ two complementary tensor-network approaches to simulate the real-time dynamics of the spin chain. First, we implement the time-dependent variational principle (TDVP)~\cite{Haegeman:2011zz,Haegeman:2015ezw} to simulate the dynamics generated by the full Hamiltonian, allowing us to extract the false-vacuum decay rate and compare its dependence on the longitudinal field with the semiclassical prediction from Eq.~\eqref{eq:dec-rate-continuum}. We then use a time-evolving block decimation (TEBD)~\cite{PhysRevLett.91.147902, PhysRevLett.93.040502} approach to simulate the Trotterised quantum circuits which will be implemented on quantum hardware in Sec.~\ref{sec:hardware}.


\subsection{Extraction of the decay rate}

\begin{figure*}[t]
    \centering
    \includegraphics[width=\textwidth]{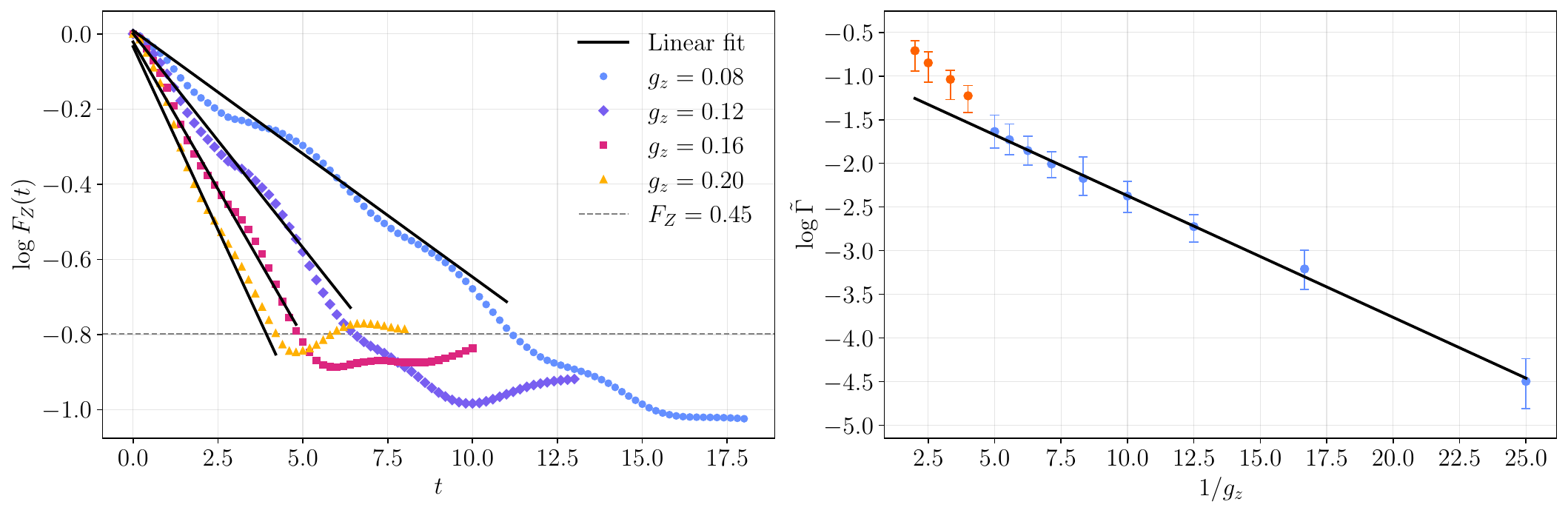}
    \caption{(Left) Real-time evolution of the averaged magnetisation defined in Eq.~(\ref{eq:fzdef}), following quenches using four representative values for $g_z$. Results from TDVP are indicated with points. The black lines show the mean linear fits obtained by averaging the slopes and intercepts over all fitting intervals. Their slopes are $-\tilde{\Gamma}$. The dashed grey line at $F_Z=0.45$ indicates the cutoff used to exclude data points in the late-time thermalisation regime. (Right) Decay rates on a log scale plotted against $1/g_z$. A linear relationship between these quantities is a signature of false vacuum decay - see Eq.~(\ref{eq:semiclassical_scaling}). The error bars indicate the systematic uncertainty arising from freedom to vary the fit range. The black line on the right panel has a gradient of $-0.139(35)$. The points plotted in orange deviate from the trend displayed by the rest, and are not included in the fit. They have larger $g_z$ values, so the semiclassical approximation is expected to be less reliable for them.}
    \label{fig:tdvp-benchmark}
\end{figure*}

To study vacuum decay, we initialise the system in the vacuum state $\ket{\mathcal{G}_\rightarrow}$ of the $\mathbb{Z}_2$-symmetric theory at $\lambda = 1/2$ and then instantaneously turn on a small positive longitudinal field strength $g_z$ as a quench. The effect of this quench lifts the threefold degeneracy of the vacuum manifold, lowering the energy density of $\ket{\mathcal{G}_\downarrow}$ relative to $\ket{\mathcal{G}_\rightarrow}$, such that the latter becomes a metastable false-vacuum state. 

We simulate the real-time dynamics by representing the quantum state as a matrix product state (MPS)~\cite{perezgarcia2007,Silvi:2017srb} and evolving it using TDVP, as implemented in ITensor~\cite{iTensor}. The accuracy of the simulation is controlled by the maximum bond dimension, $m$, which limits the amount of bipartite entanglement that can be retained throughout the simulation, and by the time step used for the numerical evolution. We assess convergence by increasing $m$ and reducing the time step until the observables of interest become insensitive to further changes in these parameters.

We perform the TDVP simulations using open boundary conditions (OBC), which are computationally more efficient for MPS algorithms than periodic boundary conditions (PBC)~\cite{Schollw_ck_2011}. Using TDVP to benchmark the real-time dynamics also introduces different sources of systematic uncertainty than TEBD (or quantum hardware simulations), offering an independent consistency check.

To minimise the boundary effects, we restrict our measurements to a central region $\mathcal{C}$ of the spin chain containing $N_{\rm act}$ sites. Since correlations and perturbations propagate at a finite characteristic velocity~\cite{Lieb:1972wy,Bravyi:2006zz}, boundary effects on the central region remain suppressed over the evolution times considered. We measure the spatially averaged $z$-axis magnetisation,
\begin{equation}
\overline{Z}(t) = \frac{1}{N_{\rm act}}
\sum_{j\in\mathcal{C}}\langle Z_j(t)\rangle~.
\end{equation}
Since the true and false vacua satisfy $\langle Z\rangle=-1$ and $\langle Z\rangle=0$, respectively, the normalised observable introduced in Eq.~\eqref{eq:fdef} becomes
\begin{equation}
F_Z(t) = 1 + \overline{Z}(t)~.
\label{eq:fzdef}
\end{equation}

In the semiclassical picture discussed in Sec.~\ref{sec:fvd}, false-vacuum decay proceeds through the nucleation of bubbles of the true vacuum. For a constant nucleation rate, and neglecting the subsequent expansion of these bubbles, the fraction of the system remaining in the false vacuum is expected to decay approximately exponentially,
\begin{equation}
    F_Z(t) \sim e^{-\tilde{\Gamma} t}~,
\end{equation}
where $\tilde{\Gamma}$ denotes the effective decay rate on the lattice. We therefore investigate the time dependence of $\log F_Z(t)$, for which an approximately linear regime provides evidence of exponential decay.

We compute $F_Z(t)$ using the TDVP with time step $\delta t=0.1$ on a chain of $N=100$ sites, taking $N_{\rm act}=50$. We have checked that increasing $N$, or decreasing $\delta t$ further has a negligible effect on our results. The MPS truncation is controlled by a maximum bond dimension $m=100$ and an SVD truncation threshold of $10^{-10}$. The dominant source of numerical uncertainty in $F_Z$ is expected to be the finite bond dimension. Comparisons with selected simulations at $m=200$ indicate that truncating the bond dimension has small but not entirely negligible effects, becoming appreciable mainly at late times, once the false vacuum has largely decayed and the decay rate can no longer be extracted. The resulting uncertainties in the extracted decay rates are negligible compared to the systematic uncertainty associated with the choice of fitting interval.

The left panel of Fig.~\ref{fig:tdvp-benchmark} shows the evolution of $\log F_Z(t)$ for several values of the longitudinal field strength $g_z$. Following an initial transient during which the curves turn over, we observe an approximately linear decrease, modulated by small oscillations\footnote{These oscillations may arise from interference between the metastable vacuum and excited resonance states populated by the quench. Analogous effects have been identified in studies of quantum-mechanical tunnelling~\cite{Lin:2025bjn}.}, consistent with exponential decay of the initial metastable state. As $g_z$ increases, the slope becomes steeper, reflecting the more rapid decay associated with the increasing energy-density difference between the false and true vacua. At later times, the curves depart from linearity, flatten, and then begin to thermalise. We extract the decay rates from straight-line fits
\begin{equation}
    \log F_Z(t) = A-\tilde{\Gamma}t~,
    \label{eq:decay_fit}
\end{equation}
restricted to the approximately linear regions, shown in black in the figure.

To exclude the late-time thermalisation regime, we restrict our analysis to times before $F_Z(t)$ first falls below $0.45$. Within this range, the extracted decay rate is sensitive to the choice of fitting interval for two reasons. First, the early-time transients persist for longer at smaller $g_z$, making it difficult to identify the onset of exponential decay precisely. Second, oscillations around the exponential decay curve can bias the extracted rate upward or downward depending on whether the fitting interval ends near a trough or a peak, respectively. To mitigate these effects and estimate the associated systematic uncertainty, we consider a range of fitting intervals.

Concretely, for each value of $g_z$, we denote the duration of the retained time series by $D$ and consider all fitting intervals of width $\min\left(\frac{D}{2},\frac{4}{M}\right)$, with $1/M$ setting the typical timescale for oscillations and determined in Appendix~\ref{app:kinkmass}. We fit Eq.~(\ref{eq:decay_fit}) over each such interval lying entirely within the retained time series and take the equally weighted mean of the extracted rates as our central estimate of $\tilde{\Gamma}$. The results are shown in the right panel of Fig.~\ref{fig:tdvp-benchmark}, with the error bars spanning the full range of extracted rates, providing an estimate of the systematic uncertainty associated with the choice of fitting interval.

For the weak longitudinal fields considered here, the energy-density difference between the false and true vacua can be determined perturbatively. Since the two degenerate vacua of concern here have $\langle Z\rangle=0$ and $\langle Z\rangle=-1$, respectively, their energy splitting per site becomes proportional to $g_z$ at leading order when $g_z \ne 0$. The continuum decay formula uses relativistic units, in which lengths are measured in units of time. If the emergent speed of light is $c$ lattice spacings per unit time, one lattice spacing corresponds to a continuum length $1/c$. The energy splitting per unit continuum length is therefore
\begin{equation}
    \Delta\mathcal{E}=c g_z+\mathcal{O}(g_z^2)~.
    \label{eq:energy_splitting}
\end{equation}
The semiclassical prediction then gives
\begin{equation}
    \log\Gamma\simeq \log\left(\frac{M}{\pi}\right)
    -\frac{\pi M^2}{c g_z}~,
    \label{eq:semiclassical_scaling}
\end{equation}
implying an approximately linear dependence of $\log\Gamma$ on
$1/g_z$, with gradient $q_{\rm sc}=-\pi M^2/c$.

The right-hand panel of Fig.~\ref{fig:tdvp-benchmark} shows the extracted decay rates on a logarithmic scale against $1/g_z$. Over the range covered by the blue points, $\log\Gamma$ is approximately linear in $1/g_z$, as predicted from the semiclassical analysis. For the largest $g_z$ values, represented using orange points, the decay rate no longer follows the same linear trend. We cautiously interpret this change as coming from the breakdown of the semiclassical approximation: Using the estimates $M\simeq 0.272$ and $c\simeq1.08$ from Appendix~\ref{app:kinkmass}, we find an exponent in Eq.~(\ref{eq:dec-rate-continuum}) that goes as $|q_{\rm sc}|/ g_z$, where $q_{\rm sc}=-\pi M^2/c\simeq-0.22$. For $g_z\gtrsim0.2$, we therefore expect to leave the domain of validity of the semiclassical approximation, as we see with the orange points.

The black line in Fig.~\ref{fig:tdvp-benchmark} has a fitted gradient of $q_{\rm eff}=-0.139(35)$, whereas the semiclassical analysis predicts a gradient of $q_{\rm sc}\simeq-0.22$. In Appendix~\ref{app:lattice-spacing}, we present evidence that lattice artefacts account for much of this discrepancy and that it can be reduced by tuning $\lambda$ closer to the critical point $\lambda_c$.


\subsection{Trotterised evolution and CircuitMPS benchmarks}
\label{sec:circuitmps}

Having established the false-vacuum dynamics using TDVP, we now study how accurately contemporary quantum devices can reproduce them, whose capabilities are limited by decoherence in the noisy intermediate-scale quantum (NISQ) era. To implement real-time dynamics with finite-depth quantum circuits, we approximate the time-evolution operator using a first-order Trotter--Suzuki product formula~\cite {Trotter:1959ytf, 10.1063/1.526596}. We decompose the Hamiltonian in Eq.~\eqref{eq:ham} into a sum of terms,
\begin{equation}
    H = \sum_i H_i~,
\end{equation}
where each $H_i$ consists of mutually commuting operators, although the different $H_i$ do not generally commute. The time-evolution operator is then approximated by
\begin{equation}
    \tilde{\mathcal{U}}(t) = \left[ \prod_i e^{-i H_i \delta t} \right]^{n_T}~,
    \label{eq:Trott}
\end{equation}
where $n_T$ denotes the number of Trotter steps and $\delta t=t/n_T$.

\begin{figure}[t]
    \centering
    \includegraphics[width=\columnwidth]{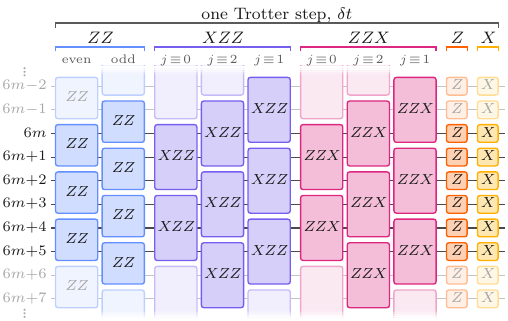}
    \caption{Schematic representation of a single first-order Trotter step of duration $\delta t$ in the bulk of the O'Brien--Fendley spin chain. Each gate represents the exponential of the corresponding Hamiltonian term. The two-site interactions are grouped into even and odd bonds, whilst the three-site interactions are grouped according to $(j\bmod 3)=0,2,1$, in that order. A representative six-site cell is highlighted, with neighbouring sites illustrating the continuation of the brickwork structure throughout the bulk.}
    \label{fig:trotter_circuit}
\end{figure}

Here, we order the Hamiltonian terms within each Trotter step to reduce the two-qubit gate depth of the resulting quantum circuit. Specifically, the terms from Eq.~\eqref{eq:ham} are applied in the order $ZZ$, $XZZ$, $ZZX$, $Z$, and $X$. Using zero-based site indices, the bulk $ZZ$ interactions are grouped into even and odd bonds, whilst the bulk three-site interactions are grouped according to $(j \bmod 3) = 0, 2, 1$, in that order. Interactions within each group act on disjoint sets of qubits, allowing parallel implementation. After the corresponding bulk interactions, the terms crossing the periodic boundary are applied separately, in increasing order of their starting site index. We use the same ordering in both the \texttt{CircuitMPS} and quantum-hardware calculations. Fig.~\ref {fig:trotter_circuit} illustrates the resulting brickwork structure of a single Trotter step in the bulk of the spin chain.

Since the constituent terms of the Hamiltonian do not commute in general, the first-order product formula introduces an error of $\mathcal{O}(\delta t^2)$ per Trotter step, with the leading contribution coming from commutators $[H_i,H_j]$. For a fixed Hamiltonian and system size, the error over the full evolution therefore scales asymptotically~\cite{PhysRevX.11.011020}, such that
\begin{equation}
    \left\|\mathcal{U}(t)-\tilde{\mathcal{U}}(t)\right\| = \mathcal{O}\!\left(t\,\delta t\right) = \mathcal{O}\!\left(\frac{t^2}{n_T}\right)~,
    \label{eq:trott_err}
\end{equation}
where $\|\cdot\|$ denotes the operator norm. Increasing $n_T$ therefore reduces the \emph{Trotterisation error} in the small-step limit but increases circuit depth and, consequently, the accumulated quantum-hardware noise. 

To benchmark the quantum circuits, we simulate the Trotterised evolution classically using the \texttt{CircuitMPS} implementation in \textsc{Quimb}~\cite{gray2018quimb}. This provides a TEBD-style approach in which the local gates comprising the quantum circuit are applied successively to an MPS. After applying these gates, the MPS is compressed to control the growth of its bond dimension. The accuracy of the \texttt{CircuitMPS} simulation of the Trotterised quantum circuit is controlled by the maximum bond dimension and truncation threshold, while the Trotterisation error determines how closely the circuit approximates evolution under the full Hamiltonian. 

Unlike TDVP, which approximates evolution under the full Hamiltonian, \texttt{CircuitMPS} implements the finite-$n_T$ product formula in Eq.~\eqref{eq:Trott}. It therefore provides a noiseless benchmark for the dynamics generated by the quantum circuit itself. Crucially, the circuit representation also allows us to implement PBCs, matching the quantum-hardware setup. This removes the need for the additional boundary sites used in the TDVP simulations, allowing us to simulate the $N=80$ site system directly.

To assess the accuracy of the Trotterised evolution, we compare the \texttt{CircuitMPS} results with TDVP simulations of the same $N=80$ site system, for longitudinal field strengths $g_z=0.08$, $0.14$, and $0.20$. The TDVP calculations use a maximum bond dimension of $m=800$, whilst the \texttt{CircuitMPS} simulations are performed with $n_T=4$, $8$, $20$, and $100$ Trotter steps, with maximum bond dimension $m=600$. For both approaches, we have checked that the effects of MPS truncation are negligible on the scale of the results presented. This allows us to investigate both the accuracy of the circuit depths accessible on current quantum hardware and the convergence toward the full Hamiltonian dynamics as $n_T$ increases.

\begin{figure*}
    \centering
    \includegraphics[width=\textwidth]
    {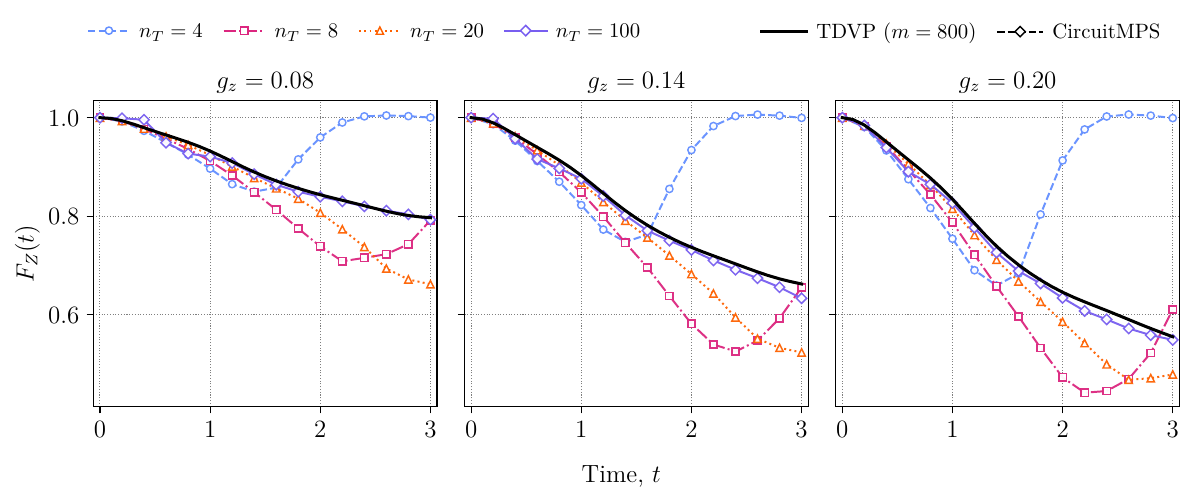}
    \caption{Trotter convergence of the real-time dynamics. Comparison of the noiseless \texttt{CircuitMPS} evolution with the TDVP benchmark for $N=80$ sites, with $g_z=0.08$, $0.14$, and $0.20$ (left to right). The shifted spatially averaged magnetisation, $F_Z(t)$, is shown for $n_T=4$, $8$, $20$, and $100$ Trotter steps. The \texttt{CircuitMPS} and TDVP calculations use maximum bond dimensions of $m=600$ and $m=800$, respectively, and the results are converged at the scale shown. At smaller Trotter depths, substantial deviations from TDVP develop at later times, including pronounced revivals for $n_T=4$. Increasing $n_T$ improves agreement with the full Hamiltonian dynamics, with $n_T=100$ closely reproducing the TDVP result over the simulated interval.}
    \label{fig:trotter_test}
\end{figure*}

Figure~\ref{fig:trotter_test} shows the convergence of the Trotterised \texttt{CircuitMPS} evolution toward the TDVP results as the number of Trotter steps increases. Each data point is generated from an independent evolution using $n_T$ Trotter steps, with step size $\delta t = t/n_T$. For all three field strengths $g_z$, increasing $n_T$ extends the time interval over which the two calculations agree. At smaller $n_T$, the discrepancy grows at later times, with the $n_T=4$ calculations showing pronounced revivals toward the initial false-vacuum configuration that are absent in the TDVP results. These deviations become progressively smaller as $n_T$ increases, with $n_T=100$ closely reproducing the TDVP dynamics for the full time window.

Increasing the number of Trotter steps increases circuit depth and, therefore, hardware errors on quantum devices. There is therefore a trade-off between Trotterisation error and hardware error when implementing these simulations. We therefore restrict the quantum-hardware calculations in Sec.~\ref{sec:hardware} to $n_T=4$, $6$, and $8$, where Trotterisation errors remain significant, as illustrated in Fig.~\ref{fig:trotter_test}. The corresponding noiseless \texttt{CircuitMPS}, performed using the same Trotterised circuits, provide the reference for each hardware implementation. While TDVP lets us assess the accuracy of the Trotterised approximation to the full Hamiltonian, \texttt{CircuitMPS} lets us assess how accurately the quantum device implements that approximation. Together, these complementary approaches allow us to distinguish Trotterisation errors from those introduced by the quantum hardware.


\section{Quantum hardware simulation}\label{sec:hardware}

Having established the false-vacuum decay dynamics using tensor-network simulations, we now study their implementation on quantum hardware. We perform the calculations on the IBM Boston device, a Heron r3 superconducting quantum processor with heavy-hex connectivity, using $N=80$ qubits, with each qubit representing a single spin of the periodic chain. As in Sec.~\ref{sec:TNs}, we set $\lambda=1/2$ and consider longitudinal fields $g_z=0.08$, $0.14$, and $0.20$. We initialise the system in the false-vacuum state $\ket{\mathcal{G}_\rightarrow}$ by applying a single layer of Hadamard gates to the qubits.

We implement the real-time evolution using the first-order Trotter decomposition introduced in Eq.~\eqref{eq:Trott}, restricting the hardware calculations to $n_T=4$, $6$, and $8$ Trotter steps. Each evolution time is obtained from an independent circuit with step size $\delta t=t/n_T$. The circuits are transpiled to the native gate set and connectivity of the Heron r3 processor, with a two-qubit gate depth of $35$ per Trotter step. The resulting circuits have two-qubit gate depths of $140$, $210$, and $280$, respectively, illustrating the increasing hardware requirements associated with reducing the Trotterisation error.


\subsection{Error mitigation and benchmarking}

Implementing quantum circuits on hardware introduces errors arising from imperfect gate implementation, decoherence and measurement. These effects modify both the magnitude and time dependence of the measured magnetisation, leading to deviations from the noiseless \texttt{CircuitMPS} calculation in Sec.~\ref{sec:circuitmps} and, in particular, tending to suppress the departure of $F_Z(t)$ from its initial value. To reduce the impact of hardware noise, we employ standard implementations of dynamical decoupling (DD)~\cite{DD} and Pauli twirling (PT)~\cite{PT}, together with TREX~\cite{TREX} for readout-error mitigation. We then investigate the additional improvement obtained from widely used error mitigation techniques such as operator decoherence renormalisation (ODR)~\cite{PhysRevD.109.114510, PRXQuantum.5.020315, Cobos:2025krn, li2026} and zero-noise extrapolation (ZNE)~\cite{PhysRevLett.119.180509}, comparing their performance against the noiseless \texttt{CircuitMPS} calculations introduced in Sec.~\ref{sec:circuitmps}.

The ODR method uses a reference circuit with a known ideal output to estimate the attenuation of the measured Pauli observables. For each simulation circuit, we construct a corresponding mirror circuit by applying $n_T/2$ Trotter steps followed by their inverse. The mirror circuit is initialised in the state $\ket{0}^{\otimes N}$ and, in the absence of noise, returns to the same state, giving the ideal expectation value $\langle Z_j\rangle_{\rm mirror}=1$ at every site. Any departure from this value therefore measures the error accumulated during the mirror evolution.

Writing the measured signal and mirror expectation values at site $j$ as $s_j(t)$ and $m_j(t)$, respectively, we approximate the effect of hardware noise by a multiplicative attenuation factor $a_j(t)$,
\begin{equation}
    s_j(t)\approx a_j(t) \langle Z_j(t)\rangle_{\rm ideal}~,
    \quad
    m_j(t)\approx a_j(t) \langle Z_j\rangle_{\rm mirror}~.
    \label{eq:odr_attenuation1}
\end{equation}
where, in the systems considered here, $\langle Z_j\rangle_{\rm mirror}=1$. This approximation assumes that the signal and mirror circuits experience sufficiently similar effective noise channels, with Pauli twirling helping to suppress coherent contributions. The corrected expectation value is then estimated by
\begin{equation}
    r_j(t)=\frac{s_j(t)}{m_j(t)}~.
    \label{eq:odr_ratio}
\end{equation}
The correction is applied independently to each Pauli observable before taking the spatial average. We add the constant contribution from the identity operator in Eq.~\eqref{eq:fdef} only after this correction.

When the mirror expectation value becomes strongly attenuated, the ODR ratio in Eq.~\ref{eq:odr_ratio} can become unreliable. We therefore retain only sites satisfying
\begin{equation}\label{eq:odr_selection}
    m_j(\gamma,t)>0.10~,\qquad\frac{m_j(\gamma,t)}{\sigma_{m_j}(\gamma,t)}\geq3~,
\end{equation}
where $\sigma_{m_j}$ is the estimated standard error of the mirror expectation value. The first requirement limits the multiplicative correction factor to less than ten, while the second requires the mirror signal to be resolved to at least three estimated standard errors. Crucially, we apply the selection criteria independently of agreement with the classical benchmark, allowing us to identify and discard poor-performing qubits using only the calibration circuits.

Denoting the set of accepted sites by $A(t)$, with $N_A(\gamma, t)$ sites retained, the ODR-corrected false-vacuum observable is then
\begin{equation}\label{eq:odr_F}
    F_{Z,\mathrm{ODR}}(\gamma,t) = 1+\frac{1}{N_A} \sum_{j\in A(\gamma,t)} \frac{s_j(\gamma,t)}{m_j(\gamma,t)}~.
\end{equation}
We require $N_A\geq N/2$ for an estimate to be retained. We discuss the dependence of $N_A$ on circuit depth and evolution time in Appendix~\ref{app:hardware_diagnostics}.

We also investigate ZNE, which estimates the zero-noise expectation value by extrapolating measurements obtained at different noise strengths. We employ gate folding to increase the effective noise strength while preserving the ideal circuit, using noise-amplification factors
\begin{equation}
    \gamma\in\{1.0,1.1,1.2,1.3,1.4\}~,
\end{equation}
where $\gamma=1$ corresponds to the device's physical noise level. Pauli twirling averages coherent errors into an effective stochastic Pauli channel, supporting an exponential description of the attenuation of Pauli observables when the noise is approximately Markovian and the error rates are uniformly rescaled. General circuits can nevertheless contain contributions with several decay rates. In the present calculations, exponential fits were substantially less stable over the restricted amplification range, where the curvature is poorly constrained and the extrapolation becomes sensitive to statistical fluctuations. We therefore use a linear fit, retaining the leading dependence on the noise strength whilst neglecting higher-order corrections.

We consider three error-mitigation procedures: ODR applied at the physical noise level, $\gamma=1$; ZNE applied directly to the measured signal; and the combination of ODR and ZNE, in which we apply the ODR correction at each noise-amplification factor before extrapolating to $\gamma=0$. An alternative to gate folding is probabilistic error amplification (PEA), which learns noise models for the different entangling layers and inserts sampled Pauli errors to achieve the target amplification factors. Although this provides more controlled noise scaling, it requires additional QPU executions to characterise the noise model of each two-qubit gate layer. This overhead is particularly relevant for the circuits considered here, which contain many distinct entangling layers. Further details on the extrapolation procedures appear in Appendix~\ref{app:hardware_diagnostics}.

\begin{figure}
    \centering
    \includegraphics[width=\columnwidth]
    {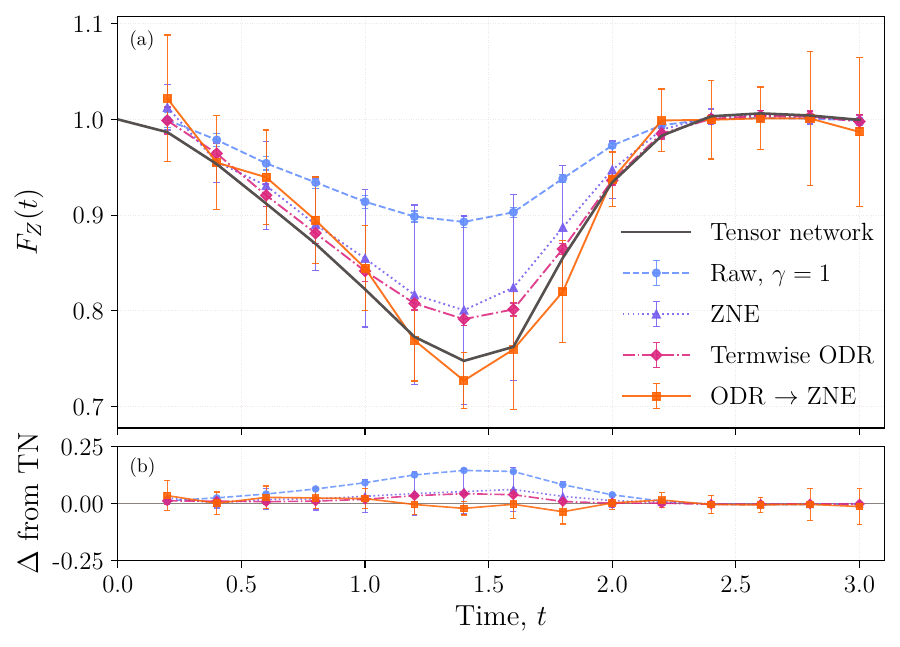}
    \caption{
    Comparison of error-mitigation procedures for the $N=80$, $g_z=0.14$, and $n_T=4$ quantum-hardware calculation. (a) Time evolution of the shifted spatially averaged magnetisation $F_Z(t)$. We compare the noiseless Trotterised \texttt{CircuitMPS} benchmark with the raw hardware measurements, ZNE, termwise ODR, and ZNE applied after ODR. Error bars denote $95\%$ confidence intervals. (b) Residuals of each hardware estimate with respect to the corresponding noiseless \texttt{CircuitMPS} result.
    }
    \label{fig:hardware_corrected}
\end{figure}

Figure~\ref{fig:hardware_corrected} compares the different mitigation procedures for the $g_z=0.14$ hardware calculation using $n_T=4$. The raw hardware measurements exhibit a substantially shallower minimum in $F_Z(t)$ than the noiseless Trotterised calculation, demonstrating the effect of hardware noise on the measured dynamics. Both ZNE and termwise ODR recover much of the missing signal, producing similar results that remain slightly above the tensor-network benchmark around the minimum. Applying ZNE after ODR brings the central values closer to the noiseless calculation, although the correction comes with considerably larger uncertainties.

The increased uncertainty of the combined procedure can be understood from the two stages of the correction. The ODR procedure divides the measured signal by the independently estimated mirror expectation value, so attenuation of the mirror signal increases the statistical uncertainty of the corrected ratio. The subsequent ZNE then introduces an additional extrapolation from measurements obtained entirely at $\gamma\geq1$ to the unmeasured zero-noise limit. Uncertainty in the fitted dependence on $\gamma$ can therefore produce substantial uncertainty in the extrapolated value, even when the corrected measurements over the sampled noise range lie relatively close together.

Although combining ODR with ZNE improves the central values in this example, the additional extrapolation increases uncertainties and can break down for deeper circuits, where amplified noise prevents reliable extrapolation. We therefore use termwise ODR at the physical noise level, $\gamma=1$, for the principal analysis of the hardware results below, whilst retaining ZNE as a cross-check.


\subsection{False-vacuum dynamics on quantum hardware}\label{sec:fvd_qc}

\begin{figure*}[t]
    \centering
    \includegraphics[width=\linewidth]{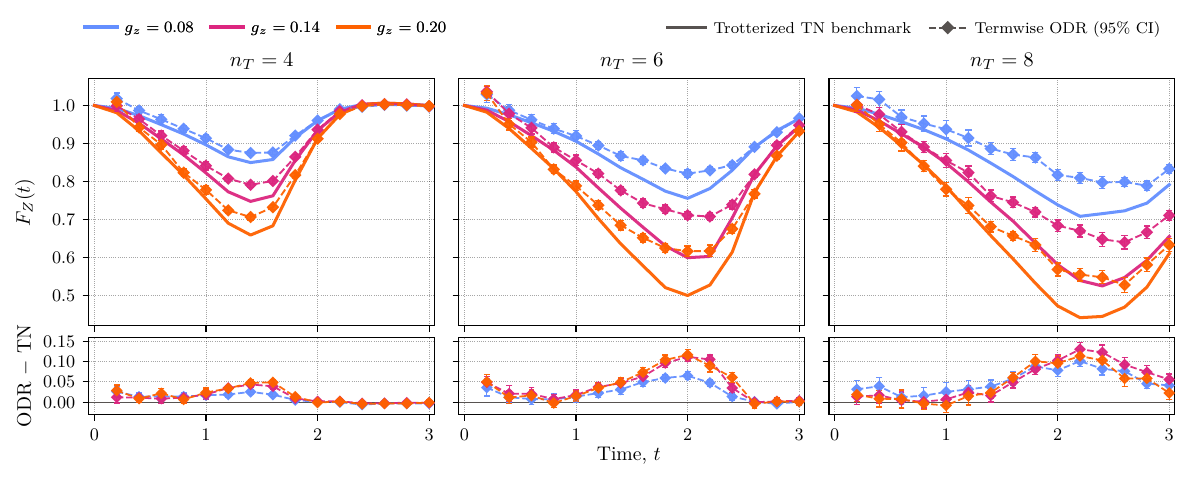}
    \caption{
    Real-time evolution of the shifted spatially averaged magnetisation $F_Z(t)$ for $N=80$ qubits and $n_T=4$, $6$, and $8$ Trotter steps (left to right), corresponding to two-qubit gate depths of $140$, $210$, and $280$, respectively. Results are shown for longitudinal field strengths $g_z=0.08$ (blue), $0.14$ (magenta), and $0.20$ (orange). Upper panels show the noiseless Trotterised \texttt{CircuitMPS} benchmarks (solid lines) and ODR-corrected quantum-hardware measurements (diamonds), with error bars denoting $95\%$ confidence intervals. Lower panels show the corresponding residuals between the hardware measurements and the classical benchmarks.
    }
    \label{fig:odr_scan_n4}
\end{figure*}

Having established the effectiveness of ODR, we now investigate the false-vacuum dynamics obtained on the IBM Boston quantum device. Figure~\ref{fig:odr_scan_n4} shows the corrected evolution for all three longitudinal field strengths, $g_z=0.08$, $0.14$, and $0.20$, using $n_T=4$, $6$, and $8$ Trotter steps. The corresponding noiseless \texttt{CircuitMPS} calculations from Figure~\ref{fig:trotter_test} provide the reference for each implemented circuit.

The noiseless \texttt{CircuitMPS} emulations show a progressively deeper minimum in $F_Z(t)$ as the longitudinal deformation $g_z$ increases, corresponding to a greater departure from the initial false-vacuum configuration. This behaviour is also reproduced by the corrected hardware measurements. For all three Trotter depths, the strongest departure occurs at $g_z=0.20$, while $g_z=0.08$ shows the weakest response. The quantum processor therefore resolves the expected dependence of the false-vacuum dynamics on the deformation strength.

Nevertheless, the residuals in the lower panels of Fig.~\ref{fig:odr_scan_n4} reveal remaining systematic discrepancies between the hardware and the \texttt{CircuitMPS} calculations. Around the minimum of $F_Z(t)$, the ODR-corrected results generally lie above the \texttt{CircuitMPS} reference, with the discrepancies becoming more pronounced for the larger deformations and deeper circuits. Although ODR recovers much of the signal suppressed by hardware noise, it does not completely remove the remaining errors.

To quantify the improvement obtained from ODR, we define the root-mean-square (RMS) discrepancy between the hardware measurements and their corresponding noiseless \texttt{CircuitMPS} calculations,
\begin{equation}
    E_m = \sqrt{\frac{1}{K}\sum_{k=1}^{K}
    \left[F_{Z,m}(t_k)-F_{Z,\tt CircuitMPS}(t_k)\right]^2}~,
    \label{eq:rms}
\end{equation}
where $m$ labels the mitigation procedure and $K$ is the number of sampled evolution times. For $n_T=4$, the raw hardware results have RMS discrepancies of $E_{\rm raw} = 0.0426$, $0.0732$, and $0.0960$ for $g_z=0.08$, $0.14$, and $0.20$, respectively. Applying ODR reduces these to $E_{\rm ODR} = 0.0141$, $0.0193$, and $0.0231$, corresponding to improvements by factors of approximately $3.0$, $3.8$, and $4.2$. Across all nine combinations of $g_z$ and $n_T$, ODR reduces the discrepancy relative to the raw hardware measurements.

These results demonstrate ODR's effectiveness in recovering the dynamics of the implemented quantum circuits, while also highlighting the limitations imposed by hardware noise. As discussed in Sec.~\ref{sec:circuitmps}, increasing the number of Trotter steps improves the approximation to the full Hamiltonian evolution but also increases circuit depth and, hence, accumulated hardware errors. At the Trotter depths considered here, the noiseless circuit dynamics can therefore differ substantially from those of the full Hamiltonian.

The two tensor-network approaches therefore provide complementary benchmarks: TDVP lets us assess the accuracy of the Trotterised approximation to the full Hamiltonian, whilst \texttt{CircuitMPS} provides a reference for the dynamics implemented on quantum hardware. Taken together, our results demonstrate that the quantum processor can resolve the deformation-dependent dynamics of a metastable vacuum across an $N=80$ spin system. However, accessing the longer evolution times required to extract false-vacuum decay rates directly from quantum hardware remains a challenge for current devices. More advanced error-mitigation techniques, such as probabilistic error amplification (PEA), could improve the accuracy of the hardware results, but their noise-learning and sampling overheads would require additional QPU time and more extensive access to quantum hardware.


\section{Conclusions}\label{sec:conclusions}

In this work, we have investigated false-vacuum decay in the O'Brien--Fendley spin chain using tensor-network simulations and quantum hardware. By introducing a longitudinal deformation that lifts the degeneracy between the vacua, we have studied the real-time evolution of an initially metastable state. Our tensor-network calculations exhibit an approximately exponential decay of the false-vacuum observable, with extracted decay rates exhibiting the expected semiclassical dependence on the vacuum energy splitting. Furthermore, as we approach the tricritical point, we show that agreement with the continuum semiclassical prediction improves as lattice artefacts are reduced. This establishes a quantitative connection between the real-time dynamics of the lattice model and the semiclassical description of false-vacuum decay.

We implemented the dynamics on an IBM quantum processor using $N=80$ qubits, demonstrating that current quantum hardware can resolve the dependence of false-vacuum dynamics on longitudinal deformation. By comparing the hardware results with TDVP simulations of the full Hamiltonian and noiseless tensor-network simulations of the Trotterised circuits, we have separately characterised the effects of Trotterisation error and hardware noise. Operator decoherence renormalisation substantially improves agreement with the noiseless circuit calculations, allowing us to recover the characteristic behaviour of the metastable state across the different deformation strengths and circuit depths.

These results provide a promising basis for extending quantum simulations of false-vacuum dynamics to longer evolution times and more demanding regimes. Further improvements in circuit fidelity and error mitigation, including noise-learning-based approaches, could allow increasingly accurate simulations, albeit with additional calibration and quantum-hardware overheads. At the same time, extending the simulations to regimes with greater entanglement growth, whether through longer evolution times or more complex interaction geometries, would increase the computational demands of classical tensor-network methods. Such extensions offer opportunities to investigate false-vacuum dynamics in regimes that become progressively more challenging for classical simulation. 

The combination of tensor-network benchmarks and quantum-hardware implementations developed here provides a framework for pursuing these directions. As quantum hardware and error-mitigation techniques continue to improve, this approach offers a route to extract non-perturbative false-vacuum decay rates directly from quantum simulations and explore real-time quantum field theoretic phenomena beyond the reach of conventional numerical methods. 

\paragraph*{\textbf{Acknowledgments}}  This project was funded and supported by the UK National Quantum Computer Centre [NQCC200921], which is a UKRI Centre and part of the UK National Quantum Technologies Programme (NQTP). MW has been partially supported by the STFC consolidated grant ST/X000664/1. SW, MS, and JI were supported by the IPPP consolidated grant, grant code ST/X000745/1. We acknowledge the Quantum Algorithm Engineering team at IBM for their continuous support during the development of this project. We acknowledge the use of ChatGPT (Astra 6.2, OpenAI) and Claude (Opus 5.5, Anthropic) as coding assistants during development and refactoring of the tensor network codes, and for language editing. The authors remain fully responsible for the results and content of the manuscript.


\appendix


\section{Extraction of the kink mass}
\label{app:kinkmass}

In this Appendix, we determine the kink mass $M$ and the effective speed of light $c$ for the O'Brien--Fendley model with $\lambda = 1/2$ and $g_z =0$. These parameters enter the continuum prediction for the false vacuum decay rate discussed in the main text. We keep $c$ explicit because, even after setting $\hbar=1$, the lattice spacing provides an independent length scale, while the Hamiltonian sets the energy scale. The velocity $c$ relates these two scales and must therefore be determined from the spectrum.

To calculate the energy of a single kink, we consider a chain of $N$ dynamical spins with fixed boundary conditions. We attach two additional spins at each end of the chain, holding them in either the $+x$ or $+z$ eigenstate, and retain the interactions across the boundaries inherited from the O'Brien--Fendley Hamiltonian. We consider three boundary conditions, denoted $xx$, $zz$, and $xz$, where the mixed $xz$ boundary conditions force a kink into the ground state. Fixing two spins at each end prevents the kink from becoming trapped at a boundary, as can occur with a single fixed spin due to the equivalent of a wetting transition \cite{Campostrini:2015uvn}.

We calculate the ground-state energies $E_{xx}(N)$, $E_{zz}(N)$ and $E_{xz}(N)$ using DMRG. To isolate the kink energy, we take the combination
\begin{equation}
    E(N) = E_{xz}(N) - \frac{1}{2}\left(E_{xx}(N)+E_{zz}(N)\right).
    \label{eq:kinkenergy}
\end{equation}
The common bulk vacuum energy and the boundary contributions cancel in this subtraction, leaving the finite-volume energy of a single kink, up to residual finite-size effects.

We assume that at sufficiently small momenta, the kink has an approximately relativistic dispersion relation,
\begin{equation}
    E^2 = M^2 + c^2 p^2,
    \label{eq:kinkdispersion}
\end{equation}
where $M$ is its rest energy. To use this relation, we need to assign a momentum to the kink in a finite chain. We take the momentum of the lowest kink state to be
\begin{equation}
    p = \pi/(N+b)\,,
    \label{eq:quant-condition}
\end{equation}
where $b$ is a free parameter that accounts for the kink scattering off the boundaries with a boundary scattering length.

\begin{figure}[t]
    \centering
    \includegraphics[width=0.9\linewidth]{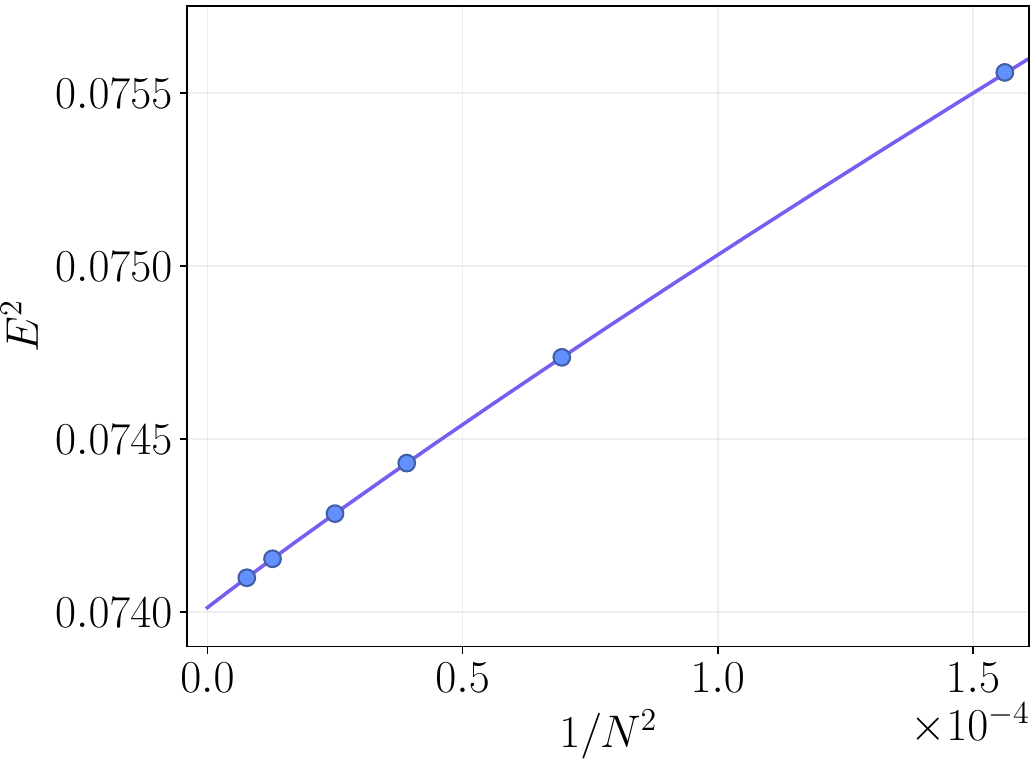}
    \caption{The squared energy of a single kink excitation plotted against $1/N^2$. The points are obtained using DMRG for $N=80,\,120,\,160,\,200,\,280,\,360$. The solid line is a fit to Eqs.~(\ref{eq:kinkdispersion}) and (\ref{eq:quant-condition}), which determine the kink mass $M$ and effective speed of light, $c$.}
    \label{fig:appAfig}
\end{figure}

Figure~\ref{fig:appAfig} shows the squared kink-state energy $E^2$ plotted against $1/N^2$ for chains with lengths between $N=80$ and 360. We checked that errors due to the finite bond dimension and truncation cutoff are negligible.

Using Eq.~(\ref{eq:quant-condition}), the dispersion relation in Eq.~(\ref{eq:kinkdispersion}) predicts an approximately linear dependence on $1/N^2$ when $b\ll N$. A fit to the numerical data for the three longest chains gives
\begin{equation}
    M\simeq0.272, \qquad c\simeq1.08,
\end{equation}
with $b\simeq6.7$. Extending the fit ansatz or varying
the range of chain lengths included in the fit leads to small
changes in the extracted parameters. In Sec.~\ref{sec:TNs}, we
use these independently determined values of $M$ and $c$ as
inputs to the continuum semiclassical prediction for the false
vacuum decay rate, which we compare with decay rates extracted
from TDVP simulations of $F_Z(t)$. The resulting uncertainty
in the continuum prediction is negligible compared with the
systematic uncertainty associated with the choice of time
intervals used to extract the decay rates.


\section{Reducing the lattice spacing}
\label{app:lattice-spacing}

In Sec.~\ref{sec:TNs}, we conclude that while numerical data for $\log\tilde{\Gamma}$ show the predicted linear dependence on $1/g_z$ when $\lambda=1/2$, the gradient of this line comes in somewhat below the continuum semiclassical prediction from Eq.~(\ref{eq:semiclassical_scaling}). Here we examine whether this mismatch is caused by lattice artefacts. To do this, we repeat our analysis at several values of $\lambda$, approaching the tricritical point at $\lambda_c\simeq0.428$ from above. The effects of the nonzero lattice spacing should get smaller as $\lambda$ is dialled towards criticality.

In Table~\ref{tab:kink-parameters}, we provide data for the kink rest energy and the effective speed of light for 5 different $\lambda$ values. We also provide data for $\Delta Z$, the difference between the spatially averaged $z$-axis magnetisations of the true and false vacua. This quantity deviates from 1 when $\lambda\neq1/2$ but (along with $M$ and $c$) is also a necessary input to the semiclassical prediction of the decay rate. Each of these quantities can be extracted from energies and ground states of finite-length spin chains using DMRG, as described in Appendix~\ref{app:kinkmass}, making use of the same endpoint boundary conditions.

\begin{table}[t]
    \centering
    \setlength{\tabcolsep}{10pt}
    \caption{Kink rest energy $M$, velocity $c$, and zero-field
    magnetisation difference $\Delta Z$ at each coupling $\lambda$. All quantities rounded to three significant figures.
    Parentheses indicate finite-size fit uncertainty in the third significant digit.}
    \label{tab:kink-parameters}
    \begin{tabular}{cccc}
        \hline\hline
        $\lambda$ & $M$ & $c$ & $\Delta Z$ \\
        \hline
        0.50 & 0.272   & 1.08 & 1      \\
        0.48 & 0.183   & 1.30 & 0.997 \\
        0.46 & 0.101   & 1.45(1)   & 0.983 \\
        0.45 & 0.0634  & 1.51  & 0.967 \\
        0.44 & 0.0299  & 1.50(3)   & 0.933 \\
        \hline\hline
    \end{tabular}
\end{table}

Table~\ref{tab:kink-parameters} shows that $M$ becomes much smaller as the critical point is approached, while $c$ remains $O(1)$. The Compton wavelength of the kink is given by $c/M$. It grows from near four at $\lambda=1/2$ to around fifty near the critical point. Although the lattice spacing is fixed to unity throughout, it becomes much smaller than physical length scales. In this sense, tuning $\lambda$ closer to $\lambda_c$ reduces the lattice spacing.

As a further consistency check, we show that near criticality, the kink mass scales with $\lambda$ as predicted using continuum CFT. 
To obtain this prediction, we follow Refs.~\cite{Zou:2017zce,Zou:2019iwr}. We identify the operator $H_I$ in Eq.~(\ref{eq:hising}) with the $\epsilon^\prime$ operator of the tricritical Ising CFT, integrated over space, plus other irrelevant operators that make suppressed contributions to low-energy quantities. With this identification, small deviations in $\lambda$ from its critical value correspond to deforming the CFT Hamiltonian with the $\epsilon^\prime$ operator (and rescaling). Since the coupling of this relevant deformation should provide the only dimensionful scale, dimensional analysis implies
\begin{equation}
M \propto |\lambda-\lambda_c|^{1/(2-\Delta_{\epsilon'})} = |\lambda-\lambda_c|^{5/4},
\label{eq:mkscaling}
\end{equation}
where $\Delta_{\epsilon'}=6/5$ is the known scaling dimension of $\epsilon^\prime$.

\begin{figure}[t]
    \centering
    \includegraphics[width=0.9\linewidth]{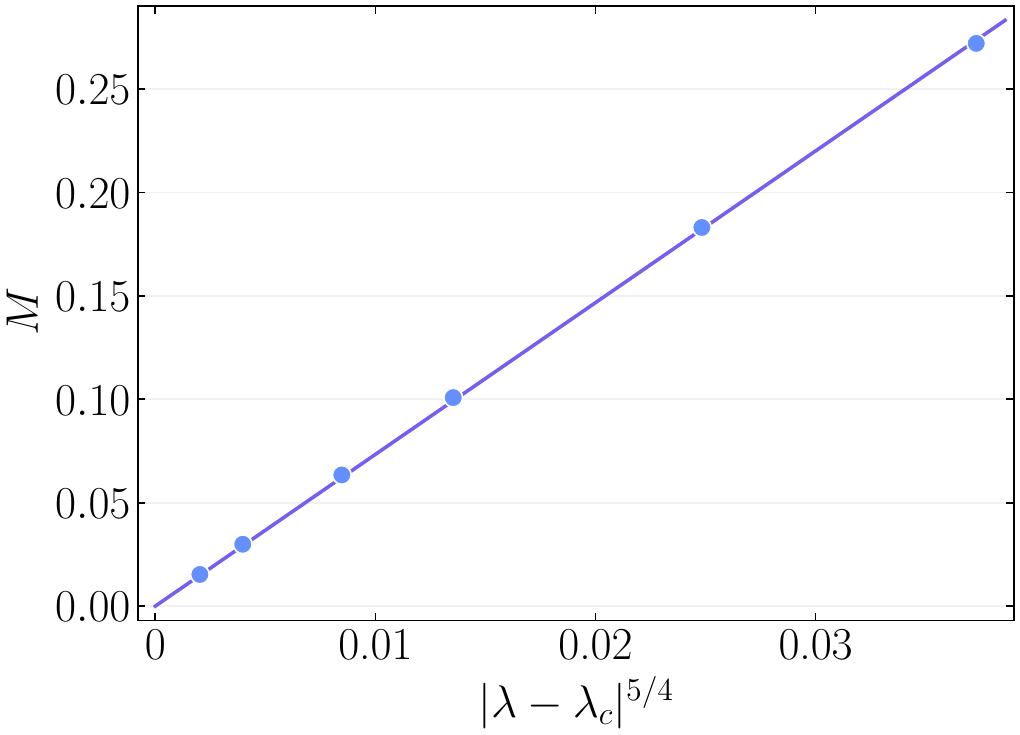}
    \caption{Plot of the kink rest energy, $M$, against the quantity $|\lambda-\lambda_c|^{5/4}$. We take $\lambda_c=0.428$, the critical coupling value from Ref.~\cite{OBrien:2017wmx}, as an input to draw the plot. A linear fit to the data is shown.}
    \label{fig:kink-mass}
\end{figure}

In Fig.~\ref{fig:kink-mass}, we compare numerical data for the kink rest energies at different values of $\lambda$ with the prediction from Eq.~(\ref{eq:mkscaling}). The proportional relationship observed in the figure is consistent with the claim that for $\lambda\rightarrow \lambda_c^{+}$, and for sufficiently low energies, the O'Brien--Fendley model is well described by the continuum tricritical Ising CFT deformed with its $\epsilon^\prime$ operator.

\begin{figure}[t]
    \centering
    \includegraphics[width=0.9\linewidth]{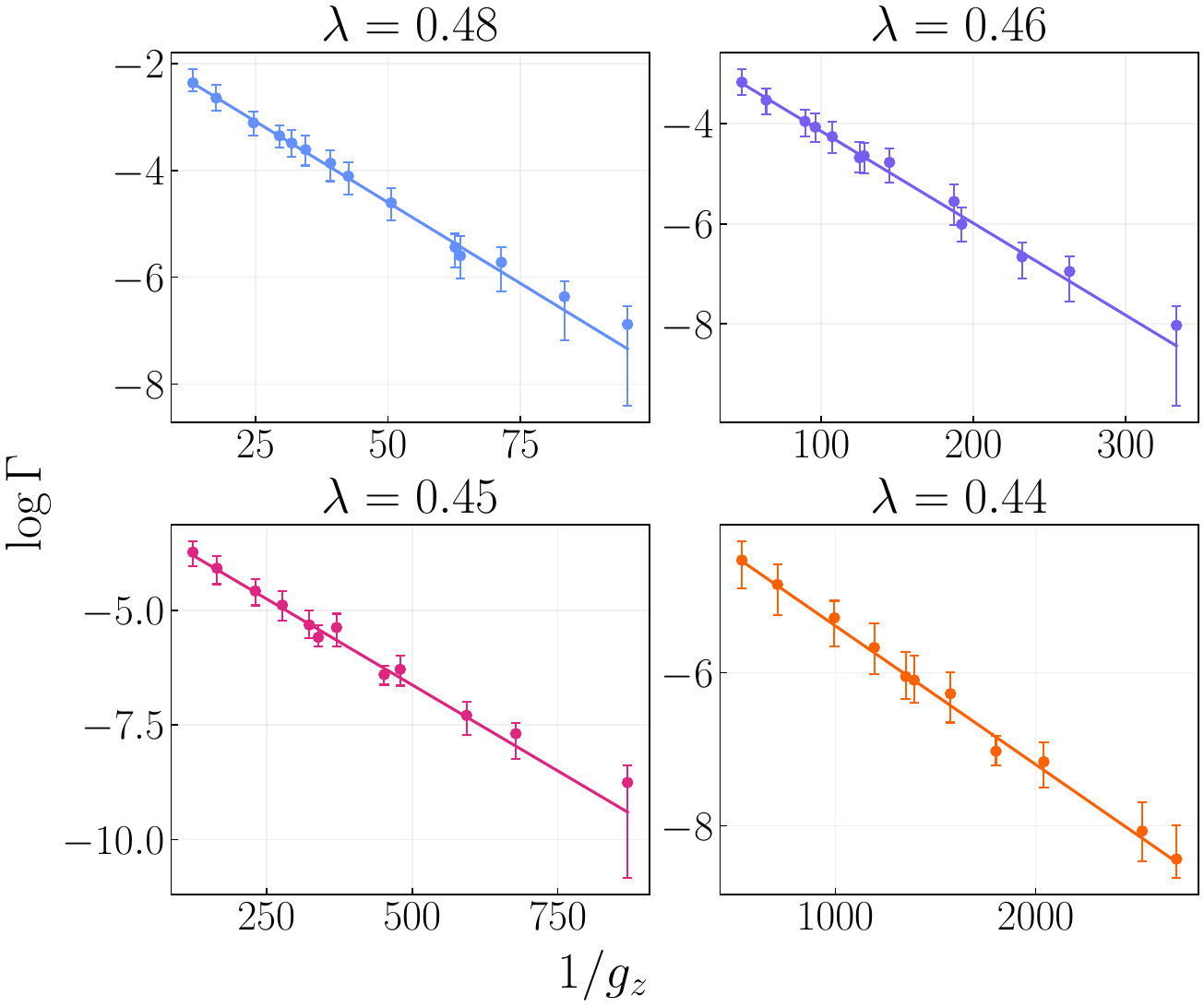}
    \caption{Comparison of the relationship between measured decay rates $\tilde{\Gamma}$ and $1/g_z$ for four values of the coupling $\lambda$ approaching the critical point.}
    \label{fig:Rates-varying-lambda}
\end{figure}

Next, we compute $F_Z(t)$ for the values of $\lambda$ in Table~\ref{tab:kink-parameters}, from which decay rates $\tilde{\Gamma}$ can be extracted. Reliably determining $\tilde{\Gamma}$ near criticality requires computing $F_Z(t)$ for much larger $t$: for the $\lambda=0.44$ runs, we use maximum simulation times of $t\sim200$. With open boundary conditions, this would require far longer chains to suppress boundary effects. We therefore perform the simulations in this Appendix directly on a lattice with an infinite number of sites, represented using an infinite matrix product state with a repeating three-site unit cell. We implement time evolution using the infinite time-evolving block decimation (iTEBD) algorithm~\cite{Vidal:2006ofj}, with a second-order Suzuki--Trotter decomposition of the time-evolution operator into exponentials of local Hamiltonian terms acting on three consecutive sites. The magnetisation is averaged over the three sites in the unit cell.

\begin{figure}[t]
    \centering
    \includegraphics[width=0.9\linewidth]{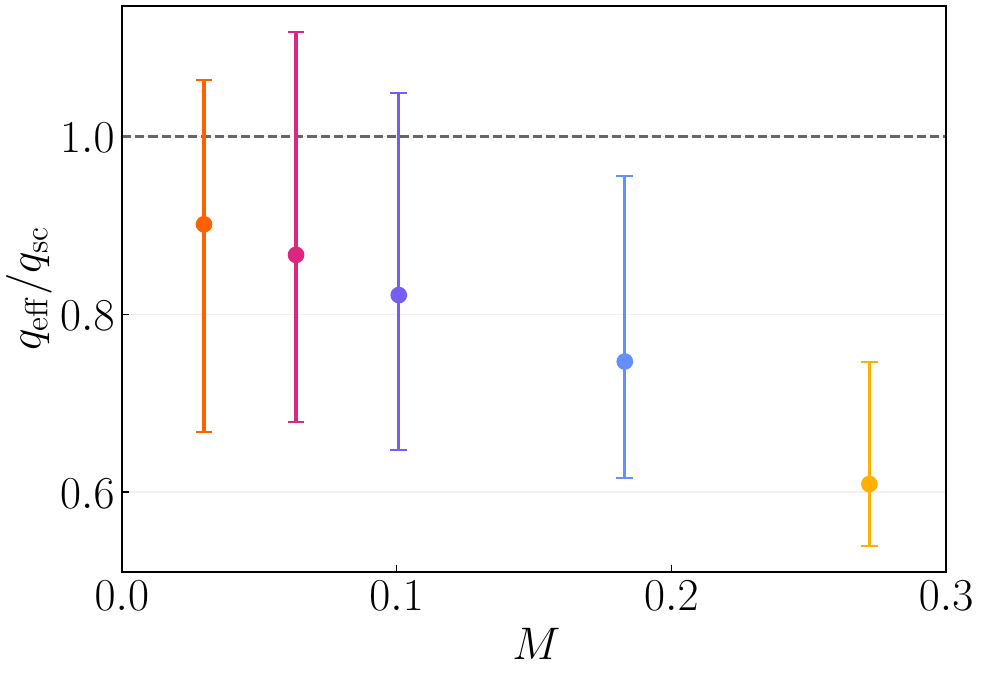}
    \caption{The ratio between gradient in a linear fit of $\log \tilde{\Gamma}$ to $1/g_z$, denoted $q_{\rm eff}$, and the continuum semiclassical prediction denoted $q_{\rm sc}$ at different values of kink mass $M$. Each point corresponds to a choice for the coupling $\lambda$ from Table.~\ref{tab:kink-parameters}. Error bars come from fit range systematic uncertainty. The results are consistent with $q_{\rm eff}$ approaching the semiclassical value as the lattice spacing is reduced.}
    \label{fig:qratio}
\end{figure}

\begin{figure*}[t]
    \centering
    \includegraphics[width=\textwidth]{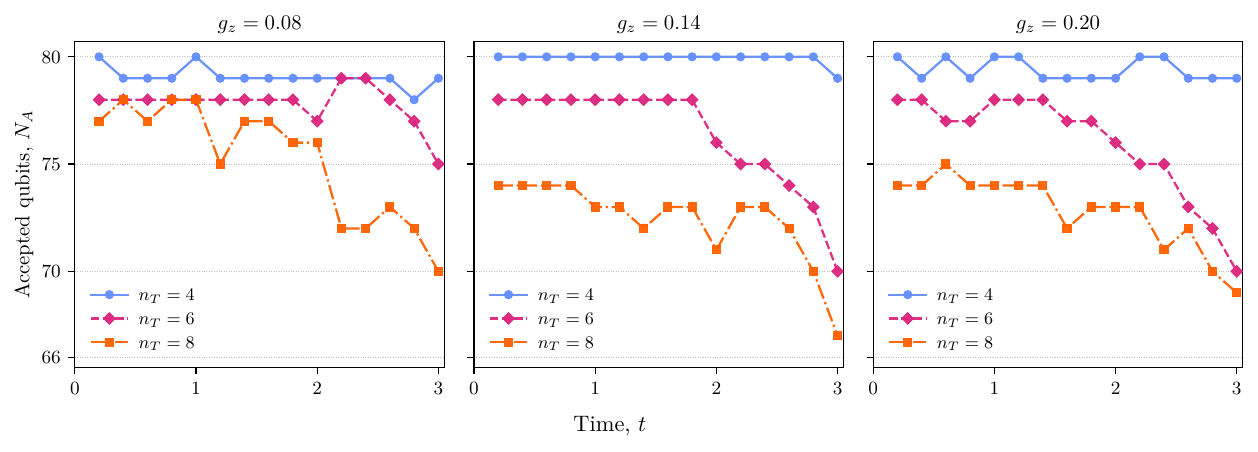}
    \caption{Number of accepted sites, $N_A$, satisfying the ODR selection criteria of Equation~\eqref{eq:odr_selection}, as a function of evolution time for the $N=80$ simulations on the IBM Boston device. Results are shown at the unamplified noise level, $\gamma=1$, for $\lambda=0.5$ and longitudinal field strengths $g_z=0.08$, $0.14$, and $0.20$ from left to right. Blue circles, magenta diamonds, and orange squares correspond to $n_T=4$, $6$, and $8$ Trotter steps, respectively. Increasing the circuit depth generally reduces the number of sites retained, with further reductions at later times most evident for $n_T=6$ and $8$. All cases remain above the minimum requirement of $N_A\geq40$ for accepting the corrected observable.}
\label{fig:odr_retained_sites}
\end{figure*}

Away from $\lambda=1/2$, the three vacua of the $g_z=0$ theory are no longer exact product states, so we must calculate the initial state for the simulation of $F_Z(t)$. We do this by starting from the $\lambda=1/2$ product vacuum state $\ket{\mathcal{G}_\rightarrow}$, expressed as an infinite MPS, and then performing imaginary-time evolution to convert it into the vacuum of the $\lambda\neq1/2$ theory with zero magnetisation. We use the full formula in Eq.~(\ref{eq:fdef}) to calculate $F_Z(t)$ from the average magnetisation, since the magnetisations in the true and false vacua are no longer integers.

Our numerical results for $F_Z(t)$ using infinite MPS are affected by systematic errors from truncating the maximum bond dimension, Trotter error, and the singular value decomposition cutoff. We used a cutoff of $10^{-11}$ and compared data taken using maximum bond dimensions of 96 and 128 and Trotter steps of 0.05 and 0.025. While the results agree closely at early times, deviations
develop at later times. We only keep data for times before a relative spread between these results exceeding 5\% develops, taking then the data with the largest bond dimension and shortest Trotter step for further analysis.

We fit the decay rates $\tilde{\Gamma}$ from the infinite MPS data for $F_Z(t)$ using the same fitting method as in Sec.~\ref{sec:TNs}. These results are summarised in Fig.~\ref{fig:Rates-varying-lambda}. We see that $\log\tilde{\Gamma}$ continues to display a linear relationship to $1/g_z$ for all values of $\lambda$, consistent with Eq.~(\ref{eq:semiclassical_scaling}). However, the centre of the range of $1/g_z$ values covered increases as the critical point is approached; this ensures that the $1/g_z$ term in Eq.~(\ref{eq:semiclassical_scaling}) spans approximately the same range at each coupling $\lambda$.

For each value of $\lambda$, a linear fit of $\log\tilde{\Gamma}$ to $1/g_z$ yields a gradient, which we denote $q_{\rm eff}$. This gradient can be compared with the continuum semiclassical prediction $q_{\rm sc} \equiv -\pi M^2/(\Delta Z\,c)$, adapting Eq.~(\ref{eq:semiclassical_scaling}) to the case when $\Delta Z\neq 1$. The ratio between the measured and predicted gradients is plotted in Fig.~\ref{fig:qratio}, for different values of the kink mass $M$, used here as a proxy for distance from the critical point. Equally, the lattice spacing in physical units decreases as $M$ approaches zero.

In Fig.~\ref{fig:qratio}, we see that as the lattice spacing decreases, the ratio between gradients approaches 1, albeit with sizeable uncertainties. These are dominated by the uncertainty that comes from the freedom to make different plausible choices for the time intervals used to extract decay rates. Nevertheless, the results are consistent with the continuum semiclassical prediction that the decay-rate exponent is recovered in the limit $\lambda\rightarrow\lambda_c^{+}$.


\section{Hardware performance and error-mitigation diagnostics}
\label{app:hardware_diagnostics}

We examine how ODR site selection depends on circuit depth and evolution time. Figure~\ref{fig:odr_retained_sites} shows the number of accepted sites, $N_A$, at the unamplified noise level, $\gamma=1$, for the $N=80$ simulations with $\lambda=0.5$ and $g_z=0.08$, $0.14$, and $0.20$. A site is retained when its mirror expectation value satisfies both conditions in Equation~\eqref{eq:odr_selection}. The accepted sites therefore have sufficiently large, statistically resolved mirror expectations to meet the requirements imposed by the ODR correction.

For $n_T=4$, almost all sites are retained throughout the simulated time interval. The number of accepted sites remains between 78 and 80 across the three longitudinal deformations, corresponding to a retained fraction of at least $97.5\%$. There is little variation with evolution time, and the corrected observable is consequently calculated using almost the entire chain.

Increasing the number of Trotter steps leads to a reduction in the number of accepted sites. For $n_T=6$ and $g_z=0.08$, 75 to 79 sites are retained, whereas stronger deformations show a more pronounced reduction at later times, reaching $N_A=70$ at $t=3$ for both $g_z=0.14$ and $0.20$. The reduction is greater for $n_T=8$, for which the accepted counts at $t=3$ are 70, 67, and 69 for $g_z=0.08$, $0.14$, and $0.20$, respectively. Although the counts fluctuate between neighbouring times, the deeper circuits generally retain fewer sites, with additional losses towards the end of the simulated interval.

This dependence on circuit depth is consistent with hardware errors having a greater effect as more Trotter steps are implemented, resulting in deeper circuits. Since the ideal mirror expectation value is unity, strong attenuation reduces the number of sites for which the ODR correction can be applied without large correction factors or substantial relative uncertainty.

All cases shown satisfy the requirement $N_A\geq N/2$. The smallest accepted count is 67, corresponding to a retained fraction of $83.75\%$, so an ODR estimate is available at every sampled time for the unamplified noise level, $\gamma=1$.

Since the Hamiltonian and initial state are translationally invariant, the exact single-site expectations are spatially uniform. Site selection would therefore leave the ideal spatial average unchanged if these exact expectations were recovered at the retained sites. The relevant consideration is instead whether spatial variations remain in the implemented calculation. Such variations can arise from the finite-step Trotterisation, residual hardware errors, and statistical fluctuations. Changing the accepted subset can then change their contribution to the corrected average.

The high retained fractions show that the ODR estimates use a substantial majority of the chain throughout the simulated interval. They do not, however, determine the size of the remaining error in the corrected observable. We therefore use the retained fractions to characterise the site selection, alongside comparison with the noiseless \texttt{CircuitMPS} results to assess the accuracy of the correction.

\bibliography{refs}{}

\end{document}